\documentclass[conference,letterpaper]{IEEEtran}

\newif\iffull
\fulltrue

\usepackage[utf8]{inputenc} 
\usepackage[T1]{fontenc}
\usepackage{url}
\usepackage{ifthen}
\usepackage{cite}
\usepackage[cmex10]{amsmath} %

\usepackage{amssymb,nicefrac,dsfont}
\usepackage{mathtools}
\DeclarePairedDelimiterX{\infdiv}[2]{(}{)}{%
  #1\;\delimsize\|\;#2%
}
\newcommand{\Dkl}{D\infdiv}

\DeclarePairedDelimiter{\norm}{\lVert}{\rVert}
\DeclareMathOperator{\supp}{supp}
\DeclareMathOperator{\diag}{diag}

\usepackage{tikz}
\usetikzlibrary{positioning,arrows}
\newtheorem{assumption}{Assumption}
\newtheorem{definition}{Definition}
\newtheorem{theorem}{Theorem}
\newtheorem{lemma}{Lemma}

\newtheorem{proposition}{Proposition}
\newtheorem{remark}{Remark}

\usepackage[capitalize]{cleveref}
\crefname{assumption}{Assumption}{Assumptions}
\crefname{remark}{Remark}{Remarks}

\begin{document}
\title{Full characterization of empirical coordination in the finite-blocklength regime\iffull---Extended version\fi}

\author{%
\IEEEauthorblockN{Olivier Massicot$^*$, Giulia Cervia$^\dagger$ and Ma\"el Le Treust$^*$}
  \IEEEauthorblockA{$^*$Univ. Rennes, CNRS, Inria, IRISA UMR 6074, F-35000 Rennes, France, Email: olivier.massicot@cnrs.fr \\
  $^\dagger$CNRS, LAMSADE, Université Paris-Dauphine PSL, Paris, France, Email: mael.le-treust@cnrs.fr\\
  $^\ddagger$IMT Nord Europe, Institut Mines-Telecom, Centre for Digital Systems, Lille, Email: giulia.cervia@imt-nord-europe.fr
  }%
  \thanks{This work was supported by the French National Agency for Research (ANR) via the project n°ANR-22-PEFT-0010 of the France 2030 program PEPR r\'eseaux du Futur. Ma\"el Le Treust gratefully acknowledge the support of the ANR under grant ANR SCOCOS (ANR-25-CE26-0626).}
}

\maketitle

\begin{abstract}
  Empirical coordination studies how agents coordinate their actions under communication constraints. We derive a second-order expansion of the minimum communication rate required for a receiver to produce, with a prescribed probability, an action sequence jointly typical with a source sequence observed by a sender, with respect to a target distribution. The second-order term is governed by a quantile of a maximum of Gaussian variables and is therefore generally non-Gaussian. Although empirical coordination is distinct from classical lossless and lossy compression, our expansion takes a form that generalizes their known Gaussian approximations. Moreover, our converse arguments recover the converse parts of these classical expansions. These connections suggest that the proof techniques developed here may apply to more general source coding problems.
\end{abstract}

\section{Introduction and main result}

Empirical coordination provides a framework for studying how agents coordinate actions under communication constraints. Its origins can be traced to Wyner's common-information model \cite{1055346}, while subsequent work characterized coordination in multi-agent networks \cite{5550277,cuff2011coordination} and from a game-theoretic perspective \cite{gossner2006optimal}. The framework has also been extended to joint source-channel settings \cite{le2017joint} and to strong coordination over noisy channels \cite{cervia2020strong}.

Finite-blocklength information theory, pioneered for channel coding by Polyanskiy et al. \cite{polyanskiy2010channel} and for lossy source coding by Kostina and Verdú \cite{kostina2012fixed}, quantifies the trade-offs that arise when the blocklength is finite. This perspective has since been developed for a range of communication and information-processing problems \cite{mary2016finite,shkel2013converse,shkel2014mismatched,hentila2020polar,egan2025risk,liu2025nonasymptotic,gunlu2025low,gunlu2024nonasymptotic,nikbakht2022joint,nikbakht2022dirty}.

This article tackles empirical coordination in the finite-blocklength regime---a largely unexplored angle, except perhaps for the work of Cervia et al. \cite{cervia2019fixed} on strong coordination. Specifically, the encoder and decoder aim to produce a sequence of symbol pairs $(U^n,V^n)$ that is $\delta_n$-jointly typical with respect to a target distribution $P_{UV}$, where $(\delta_n)$ follows the usual $\delta$-convention \cite[Convention 2.11]{csiszar2011information}, while $U_t$ with $t=1,\dots,n$ are i.i.d. according to $P_U$. This is equivalent to requiring that the empirical distribution $\hat P_{UV}$ of $(U^n,V^n)$ lies in the $\delta_n$-neighborhood of $P_{UV}$, denoted explicitly $\widehat{\mathcal T}_{\delta_n}(P_{UV})$ and implicitly $\widehat{\mathcal T}^n(UV)$.

The aim of this article is to provide a meaningful second-order expansion of $\mathsf R(n,\epsilon)$---the minimum rate required to achieve $\delta_n$-joint typicality with probability at least $1-\epsilon$---with $\epsilon\in(0,1)$ fixed and $n$ large.

A reasonable first-order term candidate is $R^*(\delta_n)$, where for $\delta\geq0$,
\begin{subequations}
  \label{eq:Rstarintro}
  \begin{align}
  R^*(\delta) &\triangleq \min_{Q_{UV}\in\widehat{\mathcal T}_\delta(UV)} && \Dkl{Q_{UV}}{P_UQ_V} \\%
  &\quad\qquad\text{s.t.} && \forall u \in \mathcal U,~Q(u) = P(u) \label{eq:sourceconstraintintro}
  \end{align}
\end{subequations}
denotes the limiting rate required to achieve $\delta$-joint typicality with $\delta>0$ fixed \cite[Theorem~3]{cuff2011coordination}. Along the lines of celebrated Gaussian approximations results of \cite{polyanskiy2010channel,kostina2012fixed}, one might further expect a second-order term of the form $\sqrt{V(\delta_n)/n}\,\mathcal Q^{-1}(\epsilon)$, where $V(\delta_n)$ is a dispersion varying with $n$ and $\mathcal Q$ is the Gaussian tail function. In sum, one \emph{expects} %
\begin{equation}
  \label{eq:expectedexpansion}
  \mathsf R(n,\epsilon) 
  = R^*(\delta_n) 
  + \sqrt{\frac{V(\delta_n)}{n}}\,\mathcal Q^{-1}(\epsilon)
  + O\!\left(\frac{\ln n}{n}\right).
\end{equation}
  
We established a converse result of this very form in our previous work \cite{massicot2027empirical} with 
\begin{equation}
  V(\delta_n) = \max_{\lambda_U \in \Lambda(\delta_n)} ~\mathsf{Var}[\lambda(U)],
\end{equation}
where $\Lambda(\delta) \subset \mathbb R^{\mathcal U}$ denotes the set of Lagrange multiplier vectors corresponding to the source constraint \eqref{eq:sourceconstraintintro} in the optimization program \eqref{eq:Rstarintro}, along with the preliminary achievability result
\begin{equation}
  \mathsf R(n,\epsilon) \leq R^*(\delta_n) + o(\delta_n),
\end{equation}
based on a loose type approximation carried out in \cite{massicot2026empirical}. These two results together justify the first-order term, but fail to capture the second-order behavior of $\mathsf R(n,\epsilon)$.

In this article, we overturn this expectation: we show that, in general, \emph{no expansion of the form \eqref{eq:expectedexpansion} holds.} A more refined characterization of the second-order behavior is nevertheless within reach under standard assumptions for $P_{UV}$ and $(\delta_n)_n$.
\begin{theorem}
  \label{thm:mainintro}
  For $P_{UV}$ satisfying \Cref{ass:generic} and $(\delta_n)_n$ satisfying \Cref{ass:deltaconv}, for all $\epsilon\in(0,1)$, as $n \to \infty$, 
  \begin{equation}
    \label{eq:Rneexpansionintro}
      \mathsf R(n,\epsilon) 
      = R^*(\delta_n) 
      + \frac1{\sqrt{n}} \mathcal P_{\delta_n}^{-1}(\epsilon) 
      + O\!\left( \frac{\ln n}n + \frac{e^{-2n\delta_n^2}}{\sqrt n} \right),
  \end{equation}
  where $\mathcal P^{-1}_{\delta}$ denotes the upper quantile function of the random variable 
  \begin{equation}
    \zeta_\delta \triangleq \max_{\lambda_U\in\Lambda(\delta)} ~\langle\lambda_U,Z_U\rangle,
  \end{equation}
  with $Z_U\sim\mathcal N(0,\Sigma_U)$ a centered Gaussian vector with covariance matrix $\Sigma_U=\diag P_U - P_U P_U^\top$. 
\end{theorem}

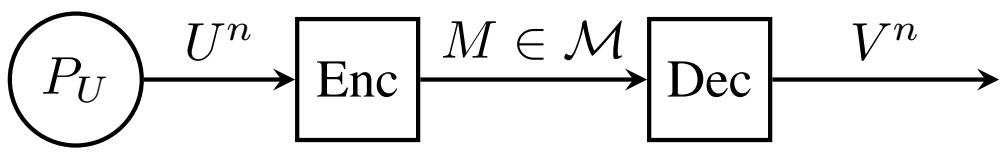
\begin{figure}
  \begin{center}
  \begin{tikzpicture}[scale=0.8, node distance=1.5cm]%
  \node (source) at (0,0) [circle,thick,draw,minimum size=0.8cm] {$P_U$};
  \node (enc) [right=1cm of source,rectangle,thick,draw,minimum size=0.8cm] {Enc};
  \node (dec) [right=of enc,rectangle,thick,draw,minimum size=0.8cm] {Dec};
  \node (sink) [right=of dec] {};
  
  \draw [thick,>=stealth,->] (source) -- node[above] {$U^n$} (enc);
  \draw [thick,>=stealth,->] (enc) -- node[above] {$M\in\mathcal M$} (dec);
  \draw [thick,>=stealth,->] (dec) -- node[above] {$V^n$} (sink);
  
  \end{tikzpicture}
  \end{center}
  \caption{Rate-constrained empirical coordination problem: $\mathcal M$ is a fixed finite message set. The objective of the encoder and decoder is to coordinate their actions in order to make the empirical distribution $\hat P_{UV}$ of the pair $(U^n,V^n)$ close to the target distribution $P_{UV}$ as often as possible.}
  \label{fig:scheme}
\end{figure}

\section{System model}
\subsection{Notation and assumptions}

Throughout this article, $\mathcal U,\mathcal V$ are finite sets, $P_{UV}\in\Delta(\mathcal U\times\mathcal V)$ is a fixed joint probability distribution where $\Delta(\mathcal X)$ denotes the set of all probability distributions over a finite set $\mathcal X$. Without loss of generality, we assume that the marginal distributions $P_U\in\Delta(\mathcal U)$ and $P_V\in\Delta(\mathcal V)$ have full support. We let $\mathcal F$ denote the support of $P_{UV}$.

When clear from context, we will omit the subscript variables and write $P(u)$ instead of $P_U(u)$ for $u\in\mathcal U$, likewise for $P_V$, the conditional probability $P_{V|U}$, the joint probability $P_{UV}$, and any other distribution. For a symbol $u\in\mathcal U$, we also let $P_{V|u}$ denote the distribution over $\mathcal V$ defined by $P_{V|u}(v) = P_{V|U}(v|u)$, and so on.

In order to simplify the analysis, we make the following generic assumption throughout the article. It ensures uniqueness of the optimal solution of \eqref{eq:Rstarintro}. %
\begin{assumption}[Genericity]\label{ass:generic}
  The nonzero conditional probabilities $(P(u|v))_{v\in\mathcal V_u}$ are all distinct for all $u\in\mathcal U$, where $\mathcal V_u \triangleq \{v \in \mathcal V : (u,v) \in \mathcal F\}$.
\end{assumption}

We let $U,U_t$ be i.i.d. random variables with distribution $P_U$ with $t = 1,2,\dots$. We let $\mathsf{Var}$ denote the variance of random variables and let $\Dkl{\cdot}{\cdot}$ denote the Kullback--Leibler divergence, measured in nats. More generally, base $e$ is used throughout this article, with $\ln$ denoting the natural logarithm. The infinity norm on $\mathbb R^k$ is simply denoted $\norm{\cdot}$, and $\langle \cdot,\cdot\rangle$ denotes the standard inner product on $\mathbb R^k$, for any integer $k$.

Below, we define the notion of typicality with respect to the fixed joint distribution $P_{UV}$, and a fixed sequence of thresholds $(\delta_n)$ satisfying the $\delta$-convention, \cite[Convention 2.11]{csiszar2011information}.

\begin{assumption}[$\delta$-convention]
  \label{ass:deltaconv}
  $(\delta_n)_{n\in\mathbb N}$ is a sequence of positive real numbers such that $\delta_n \to_n 0$ yet $n\delta_n^2\to_n\infty$.
\end{assumption}

With this convention in hand, we say that a sequence $(u^n,v^n)$ is \emph{jointly typical,} denoted $(u^n,v^n) \in \mathcal T^n(UV)$ (without explicit dependence on $P_{UV}$ nor $(\delta_n)$), if 
for all $(u,v)\in\mathcal U\times\mathcal V$,
\begin{itemize}
  \item if $P(u,v) > 0$, i.e., $(u,v) \in \mathcal F$, 
  \begin{equation}
    \left|\frac1nN(u,v|u^n,v^n) - P(u,v)\right| \leq \delta_n,
  \end{equation}
  \item and if $P(u,v) = 0$, $N(u,v|u^n,v^n) = 0$,
\end{itemize} 
where $N(u,v|u^n,v^n)$ is the number of occurrences of the pair $(u,v)$ in the sequence $(u^n,v^n)$.

\subsection{Formulation of the problem}

An encoder observes the sequence $U^n=(U_1,\dots,U_n)$ and sends a message $M$ to a decoder, which produces an output sequence $V^n$, as depicted in \cref{fig:scheme}. The goal of the encoder and decoder is to coordinate the decoder output with the source sequence, more specifically to make the sequences $(U^n,V^n)$ jointly typical with respect to $P_{UV}$ \emph{as often as possible.} The only constraint is that $n$ is fixed, and the message $M$ must be in a fixed finite set $\mathcal M$. 

\begin{definition}
  \label{def:achiev}
  The target distribution $P_{UV}$ is $(n,|\mathcal M|,\epsilon)$-achievable with $\epsilon>0$ if there exists a code $(\sigma,\tau)$ producing message $M=\sigma(U^n)$ and output $V^n=\tau(M)$ such that
  \begin{equation}
    \mathbb P[(U^n,V^n) \not\in \mathcal T^n(UV)] \leq \epsilon.
  \end{equation}
  Such a code is called an $(n,|\mathcal M|,\epsilon)$-code. 
  Accordingly, we define the optimal rate as
  \begin{equation}
    \mathsf R(n,\epsilon)
    \triangleq \min\left\{\frac{\ln |\mathcal M|}n, ~\exists\,\text{an $(n,|\mathcal M|,\epsilon)$-code}\right\}.
  \end{equation}
  The dependence on $P_{UV}$ and $(\delta_n)_n$ is left implicit henceforth.
\end{definition}

\section{Connection to classical results}

The form \eqref{eq:Rneexpansionintro} generalizes the classical Gaussian approximation: when $\Lambda(\delta) = \{\lambda_U\}$ is a singleton, the random variable $\zeta_\delta$ reduces to a Gaussian random variable, and hence 
\begin{equation}
    \mathcal P_\delta^{-1}(\epsilon) = \sqrt{\mathsf{Var}[\lambda(U)]} \, \mathcal Q^{-1}(\epsilon)
\end{equation}
For empirical coordination, the set $\Lambda(\delta)$ is often not a singleton (see \eqref{eq:Lambda_delta}); this explains the failure of \eqref{eq:expectedexpansion}. 

An indirect
corollary of \Cref{thm:mainintro} is the classical Gaussian approximation for lossless compression. Indeed, for the target distribution $P_{UV}$ with $P(u,v) = P(u) \delta_{uv}$ (and any positive sequence $(\delta_n)_n$), the joint typicality criterion is equivalent to lossless recovery together with source typicality:
\begin{equation}
  (U^n,V^n) \in \mathcal T^n(UV) \,\iff\, U^n = V^n \text{ and } U^n \in \mathcal T^n(U).
\end{equation}
Program \eqref{eq:Rstarintro} admits a single Lagrange multiplier vector, the self-information $\imath_U$ (i.e., $\imath(u) = \ln 1/P(u)$). The expansion \eqref{eq:Rneexpansionintro} reduces to the classical result of \cite{Yushkevich1953,strassen1962asymptotische}:
\begin{equation}
    \mathsf R_{\text{lossless}}(n,\epsilon) 
    = H(U) 
    + \sqrt{\frac{\mathsf{Var}[\imath(U)]}{n}} \mathcal Q^{-1}(\epsilon)
    + O\!\left( \frac{\ln n}n\right).
\end{equation}

More strikingly, the rate-distortion program (counterpart of \eqref{eq:Rstarintro} when the objective is to fulfill a distortion criterion of the form $\mathbb P[d(U^n,V^n) > D] \leq \epsilon$) admits a unique source multiplier vector: precisely the tilted information \cite[Definition~6]{kostina2012fixed}. So, while the empirical coordination problem under our scrutiny does not encompass the lossy compression setting and \Cref{thm:mainintro} does not apply directly, the expansion \eqref{eq:Rneexpansionintro} of the same theorem is identical to the Gaussian approximation for the rate-distortion problem \cite[Theorem~10]{kostina2012fixed}. This suggests a deeper connection between the three problems (empirical coordination, lossless compression, and lossy compression), hinting that the techniques we develop for empirical coordination may be ported to %
the finite blocklength analysis of general source coding problems.

We propose a further discussion in \iffull\Cref{sec:appconnection}\else\cite[Section~A]{extended}\fi.

\section{Properties of the expansion}

We now discuss two aspects of the expansion in \Cref{thm:mainintro}: the relation of its second-order term to the Gaussian approximation, and an explicit expression for the optimizer and Lagrange multipliers. A proof overview follows in \Cref{sec:proofs}; the formal proofs are \iffull in the appendix\else in the extended version of this work \cite{extended}\fi.

\subsection{Relating $\mathcal P_\delta^{-1}$ with the Gaussian upper quantile function}

The upper quantile function $\mathcal P_\delta^{-1}$ is properly defined as the generalized inverse of $\mathcal P_\delta$ (defined by $\mathcal P_\delta(r) = \mathbb P[\zeta_\delta > r]$), 
namely,
\begin{equation}
  \mathcal P_\delta^{-1}(\epsilon) 
  \triangleq \inf~\{r \in \mathbb R : \mathcal P_\delta(r) \leq \epsilon\}.
\end{equation}

\begin{remark}
  Even when $\Lambda(\delta)$ is not a singleton, as $\epsilon$ vanishes,
  \begin{equation}
    \mathcal P_\delta^{-1}(\epsilon) \sim \sqrt{V(\delta)} \mathcal Q^{-1}(\epsilon), 
  \end{equation}
  where $V(\delta)$ denotes the largest variance of the random variable $\lambda(U)$ over all $\lambda_U\in\Lambda(\delta)$. (Both sides are $0$ when $V(\delta)=0$.) %
  The equivalence is uniform in $\delta$; 
  this is the result of the following proposition.
\end{remark}

\begin{proposition}
  \label{prop:largest_variance}
  For all $\delta >0$, for all $\epsilon\in(0,1)$,
  \begin{equation}
    \sqrt{V(\delta)}
    \mathcal Q^{-1}(\epsilon) \leq \mathcal P_\delta^{-1}(\epsilon) 
    \leq \sqrt{V(\delta)}
    \mathcal Q_{|\mathcal U|-1}^{-1}(\epsilon),
  \end{equation}
  where $\mathcal Q$ is the Gaussian tail probability and for any positive integer $k$, $\mathcal Q_k$ is the tail probability of the $\chi$ distribution with $k$ degrees of freedom. Moreover, for all integer $k$, as $\epsilon>0$ vanishes,
  \begin{equation}
    \mathcal Q^{-1}_k(\epsilon) = \mathcal Q^{-1}(\epsilon) + O\!\left(\frac{\ln \mathcal Q^{-1}(\epsilon)}{\mathcal Q^{-1}(\epsilon)}\right).
  \end{equation}
\end{proposition}
The Gaussian term in this equivalence is the one appearing in the converse bound we derived in \cite{massicot2027empirical}.

\subsection{Explicit expression of the optimal solution}

\begin{remark}
  Expressly thanks to \Cref{ass:generic}, there exists a threshold $\bar\delta>0$, smaller than a quarter of the smallest nonzero mass of $P_{UV}$, such that the strict order of $(P(u|v))_{v\in\mathcal V_u}$ is the same as that of $(Q(u,v)/Q'(v))_{v\in\mathcal V_u}$ for any two distributions $Q_{UV},Q_{UV}' \in \Delta(\mathcal F)$ with $\norm{Q_{UV} - P_{UV}},\norm{Q_{UV}' - P_{UV}} \leq \bar\delta$. %

  Consequently, we can access the unique optimal solution $P_{UV}^*(\delta)$ for all $\delta\in(0,\bar\delta]$ (and thus $V(\delta)$, $R^*(\delta)$), in closed form:
  \begin{equation}
    P^*(\delta)(u,v)
    = \begin{cases}
      P(u,v) - \delta, &\!\text{if } v \in \mathcal V_u^> \text{ or } v = v_u^>\\
      P(u,v), &\!\text{if } v = v_u^= \\
      P(u,v) + \delta, &\!\text{if } v \in \mathcal V_u^< \text{ or } v = v_u^<\\
      0 &\text{otherwise,}
    \end{cases}
  \end{equation}
  where for each $u \in \mathcal U$, $\mathcal V_u$ is partitioned into two strict halves with the median(s) standing out according to the order induced by $P(u|v)$:
  \begin{itemize}
    \item When $|\mathcal V_u|$ is odd (let $\mathcal U_1$ denote the set of such $u$), the median is the unique element $v_u^=$ such that half of the remaining indices $v \in \mathcal V_u$ have $P(u|v) > P(u|v_u^=)$ (let $\mathcal V_u^>$ denote these indices), and the other half have $P(u|v) < P(u|v_u^=)$ (let $\mathcal V_u^<$ denote these indices).
    \item When $|\mathcal V_u|$ is even (let $\mathcal U_0$ denote the set of such $u$), there are two medians $v_u^<$ and $v_u^>$ such that $P(u|v_u^<) < P(u|v_u^>)$, and half of the remaining indices $v \in \mathcal V_u$ have $P(u|v) > P(u|v_u^>)$ (let $\mathcal V_u^>$ denote these indices), and the other half have $P(u|v) < P(u|v_u^<)$ (let $\mathcal V_u^<$ denote these indices).
  \end{itemize}
  The set of Lagrange multipliers can be explicitly characterized as well: for $\delta\in(0,\bar\delta]$,
  \begin{equation}
    \label{eq:Lambda_delta}
    \Lambda(\delta) = \prod_{u \in \mathcal U}
    \begin{cases}
      [i_{u,v_u^<}(\delta), i_{u,v_u^>}(\delta)], & u \in \mathcal U_0,\\
      \{i_{u,v_u^=}(\delta)\}, & u \in \mathcal U_1,
    \end{cases}
  \end{equation}
  where
  \begin{equation}
    i_{uv}(\delta) = \ln \frac{P^*(\delta)(u,v)}{P(u)P^*(\delta)(v)}.
  \end{equation}
  Thus, the parity of the support determines the freedom in each multiplier component: an odd-sized $\mathcal V_u$ fixes $\lambda_u$, whereas an even-sized $\mathcal V_u$ leaves it in an interval. %
\end{remark}

\section{Proof overview}
\label{sec:proofs}

\subsection{A general converse lemma}

The converse argument relies on the generalization of \cite[Lemma~3]{massicot2027empirical} to any function, stated below, and a multivariate Berry-Esseen theorem. We postpone this last step to the final subsection, at which point we will apply the Berry-Esseen theorem for the achievability result simultaneously.

\begin{lemma}
  \label{lem:genconverse}
  For all functions $\phi \colon \mathbb R^{\mathcal U} \to \mathbb R$, $\gamma\in\mathbb R$ and $(n,|\mathcal M|,\epsilon)$-codes, we have the following bound:
  \begin{equation}
    \label{eq:genpreBE}
    \mathbb P\!\left[\phi(\hat P_U) \geq R + \gamma\right] 
    \leq \epsilon + (n+1)^{|\mathcal U||\mathcal V|} e^{-n(\gamma+\Gamma)},
  \end{equation}
  where as usual $\hat P_{UV}$ denotes the type of $(U^n,V^n)$, $\hat P_U$ denotes the type of $U^n$, $R = \frac1n \ln |\mathcal M|$ is the rate of the code, with
  \begin{align}
    \Gamma = \inf_{Q_{UV}\in\widehat{\mathcal T}^n(UV)} ~\Dkl{Q_{UV\!\!}}{\!\!P_UQ_V} - \phi(Q_U),
  \end{align}
  and 
  \begin{equation}
    \widehat{\mathcal T}^n(UV) \triangleq \{Q_{UV}\in\Delta(\mathcal F), 
    ~\|Q_{UV}-P_{UV}\|\leq \delta_n\},
  \end{equation}
  so that $(U^n,V^n) \in \mathcal T^n(UV)$ if and only if $\hat P_{UV} \in \widehat{\mathcal T}^n(UV)$.
\end{lemma}

We may apply \Cref{lem:genconverse} with $\phi$ defined through
\begin{equation}
    \phi(\hat P_U) = R^*(\delta_n) + \max_{\lambda_U \in \Lambda(\delta_n)} ~\langle\lambda_U, \hat P_U-P_U\rangle.
\end{equation}
This is specifically chosen to match the first-order behavior of $\rho_{\delta_n}$ as we will see in the achievability analysis, and leverage the saddle point property of Lagrange multipliers: thanks to \cite[Lemma~1]{massicot2027empirical}, $\Gamma \geq 0$ under \Cref{ass:generic}. As a result, with $\gamma = |\mathcal U||\mathcal V|\ln (n+1)/n + \ln n/n = O(\ln n/n)$,  
\begin{equation}
  \label{eq:converseineq}
  \mathbb P\!\left[\!R^*(\delta_n) + \!\max_{\lambda_U \in \Lambda(\delta_n)} \langle\lambda_U, \hat P_U-P_U\rangle \geq \mathsf R(n,\epsilon) + \gamma\right] 
  \! \leq \epsilon + \frac1{n}.
\end{equation}
In the last subsection, we will apply the multivariate Berry-Esseen theorem to estimate the left-hand side probability and deduce the converse result.

\begin{IEEEproof}[Proof of \Cref{lem:genconverse}]
  Below, we let $\hat P_{UV}$ denote the type of $(U^n,V^n)$ or $(u^n,v^n)$ depending on the context. Let $(\sigma,\tau)$ be an $(n,|\mathcal M|,\epsilon)$-code and denote by $U^n,M,V^n$ the corresponding random variables induced by the code. For all $\gamma\in\mathbb R$,
\begin{align}
	&\mathbb P[\phi(\hat P_U) \geq R + \gamma] -\epsilon\\
	&\leq \mathbb P[\phi(\hat P_U) \geq R + \gamma, ~\hat P_{UV}\in \widehat{\mathcal T}^n(UV)] \\
	&\leq \sum_{u^n,m,v^n} P(u^n) P(v^n|m) \mathds1_{\hat P_{UV}\in \widehat{\mathcal T}^n(UV)} \frac{e^{n(\phi(\hat P_U)-\gamma)}}{|\mathcal M|} \\
	&\leq e^{-n(\gamma+\Gamma)} \sum_{u^n,v^n} P(u^n) Q(v^n) e^{n \Dkl{\hat P_{UV}}{P_U \hat P_V}} \\
	&\leq e^{-n(\gamma+\Gamma)} \sup_{v^n\in\mathcal V^n} \sum_{u^n} P(u^n) e^{n \Dkl{\hat P_{UV}}{P_U \hat P_V}}.
\end{align}
where $P(u^n,m,v^n)$ is the probability of the triple $(u^n,m,v^n)$ under the source distribution $P_U$ and the fixed code, and $Q_{MV^n}$ is the probability distribution defined as $Q(m,v^n) = \frac1{|\mathcal M|} P(v^n|m)$. Above, we have used the fact that $\mathds1_{x\geq0} \leq \exp(x)$, and the definition of $\Gamma$ in \Cref{lem:genconverse}.

We may now leverage the method of types: for any given sequence $v^n\in\mathcal V^n$,
\begin{align}
  &\sum_{u^n} P(u^n) e^{n \Dkl{\hat P_{UV}}{P_U \hat P_V}} \\
  &= \sum_{T_{U|V}} \mathbb P[\hat P_{U|V} = T_{U|V}] e^{n \Dkl{\hat P_{UV}}{P_U \hat P_V}} \\
  &\leq (n+1)^{|\mathcal U||\mathcal V|}, \label{eq:methodoftypes}
\end{align}
where \eqref{eq:methodoftypes} follows from \cite[Lemma~2.6]{csiszar2011information} and the fact that there are at most $(n+1)^{|\mathcal U||\mathcal V|}$ conditional types.
\end{IEEEproof}

\subsection{Average performance of a random codebook}

We prove the achievability by carefully examining the average performance of a random codebook. In this section, fix $n, \mathcal M$ and let $C = (V^n_m)_{m\in\mathcal M}$ be a random codebook, with each $V_{t,m}$ drawn independently according to $P^*_V(\delta_n)$. We denote by $p_C$ the probability that the pair $(U^n,V^n)$ falls outside the typical set given the code $C$. We already know the following inequality.

\begin{lemma}[from {\cite[Lemma~1]{massicot2026empirical}}]
  \label{lem:avgperf}
  Letting $\Pi(U^n)$ denote the probability that $\hat V^n$ (with $\hat V_t$ drawn i.i.d. according to $P_V^*(\delta_n)$) is typical with $U^n$, we have
  \begin{equation}
    \label{eq:epcpi}
    \mathbb E[p_C] \leq \mathbb E[\exp(-|\mathcal M| \Pi(U^n))].
  \end{equation}
\end{lemma}

Obviously, if the right-hand side of \eqref{eq:epcpi} is provably smaller than some $\epsilon>0$, then there exists at least one codebook $C$ such that $p_C \leq \epsilon$, i.e., $\mathsf R(n,\epsilon) \leq \nicefrac1n \ln |\mathcal M|$. The goal is thus to estimate $\Pi(u^n)$, at least for $n$ large enough and for ``typical'' sequences $u^n$. 

\subsection{The method of types}

In the following, $\Delta_k(\mathcal X)$ denotes the set of types with denominator $k$ over a finite set $\mathcal X$, and $\Delta(\mathcal Y|x^k)$ the set of conditional types over $\mathcal Y$ given a sequence $x^k \in \mathcal X^k$ when $\mathcal X,\mathcal Y$ are finite sets. Armed with this notation, we can reinterpret the definition of $\Pi$ through the method of types: 
\begin{align}
  \Pi(u^n) 
  &= \sum_{\substack{v^n \in \mathcal V^n:\\ (u^n,v^n) \in \mathcal T^n(UV)}} \mathbb P[\hat V^n = v^n] \\
  &= \sum_{\substack{T_{V|U} \in \Delta(\mathcal V|u^n):\\\hat P_UT_{V|U} \in \widehat{\mathcal T}^n(UV)}} \mathbb P[\hat P_{\hat V|U} = T_{V|U}] \\
  &\geq \sup_{\substack{T_{V|U} \in \Delta(\mathcal V|u^n):\\\hat P_UT_{V|U} \in \widehat{\mathcal T}^n(UV)}} ~\mathbb P[\hat P_{\hat V|U} = T_{V|U}],
\end{align}
where $\hat P_{U\hat V}$ denotes the joint type of the pair $(u^n,\hat V^n)$ (hence $\hat P_{\hat V|U}$ denotes the conditional type of $\hat V^n$ given $u^n$).

This rewriting is only possible thanks to the i.i.d. nature of the random variables $\hat V_t$. Moreover, $\mathbb P[\hat P_{\hat V|U} = T_{V|U}]$ can be estimated using a standard method of types argument (specifically \cite[Lemma~2.6]{csiszar2011information}), so that
\begin{equation}
  \Pi(u^n) 
  \geq (n+1)^{-|\mathcal U||\mathcal V|} e^{-n\hat \rho(u^n)}, \label{eq:pirhohat}
\end{equation}
where we aptly define
\begin{align}
  \hat \rho(u^n) 
  &\triangleq \inf_{\substack{T_{V|U} \in \Delta(\mathcal V|u^n):\\\hat P_UT_{V|U} \in \widehat{\mathcal T}^n(UV)}} \Dkl{T_{V|U}}{P_V^*(\delta_n)\,|\,\hat P_U} \\
  &= \inf_{\substack{T_{UV} \in \Delta_n(\mathcal U\times\mathcal V):\\ T_U = \hat P_U\\T_{UV} \in \widehat{\mathcal T}^n(UV)}} ~\Dkl{T_{UV}}{\hat P_UP_V^*(\delta_n)}. \label{eq:rhohat}
\end{align}
Up to polynomial factors, this is an accurate estimate of $\Pi(u^n)$, as the method of types also gives
\begin{equation}
  \Pi(u^n) 
  \leq (n+1)^{|\mathcal U||\mathcal V|} e^{-n\hat \rho(u^n)},
\end{equation}
though we will not use this upper bound.

\subsection{A type approximation}

Program \eqref{eq:rhohat} is somewhat inconvenient in that it involves an optimization over types, a discrete range. Nonetheless, for large $n$, the set of types becomes dense in the set of all probability distributions, allowing us to approximate the discrete optimization by a continuous one. With this perspective in mind, we define the continuous counterpart of $\hat \rho(U^n)$ as
\begin{subequations}
  \label{eq:rho}
  \begin{align}
    \rho_{\delta}(\hat P_U)  &\triangleq \min_{Q_{UV}\in\mathbb R^{\mathcal F}} && \Dkl{Q_{UV}}{\hat P_UP_V^*(\delta)} \label{eq:rhoobjective} \\%
    &\qquad~\text{s.t.} && \forall u \in \mathcal U,~Q(u) = \hat P(u), \label{eq:sourceconsrho} \\
    &&& \forall (u,v) \in \mathcal U\times\mathcal V, \label{eq:typconsrho}\\
    &&& ~P(u,v) - \delta \leq Q(u,v) \leq P(u,v) + \delta. \nonumber
  \end{align}
\end{subequations}

\begin{lemma}
  \label{lem:qstar}
  Under \Cref{ass:generic}, for all $\delta \in (0,\bar\delta]$ and all $\hat P_U \in \Delta(\mathcal U)$ such that $\norm{\hat P_U - P_U} < \delta$, there exists a unique optimal solution $Q_{UV}^*(\hat P_U,\delta)$ of \eqref{eq:rho}, whose weights are $Q^*(\hat P_U,\delta)(u,v) = 0$ for $(u,v) \not\in\mathcal F$,
  \begin{align}
    Q^*(\hat P_U,\delta)(u,v)
    &= \begin{cases}
      P(u,v) - \delta, &\!\text{if } v \in \mathcal V_u^> \\
      P(u,v) + \hat P(u) - P(u), &\!\text{if } v = v_u^= \\
      P(u,v) + \delta, &\!\text{if } v \in \mathcal V_u^<,
    \end{cases}
  \end{align}
  for $(u,v) \in \mathcal F$ when $u\in\mathcal U_1$, and
  \begin{align}
    &Q^*(\hat P_U, \delta)(u,v) \nonumber\\
    &= \begin{cases}
      P(u,v) - \delta, &\!\text{if } v \in \mathcal V_u^> \\
      P(u,v) - \delta + \max(0,\hat P(u) - P(u)), &\!\text{if } v = v_u^> \\
      P(u,v) + \delta + \min(0,\hat P(u) - P(u)), &\!\text{if } v = v_u^< \\
      P(u,v) + \delta, &\!\text{if } v \in \mathcal V_u^<,
    \end{cases}
  \end{align}
  for $(u,v) \in \mathcal F$ when $u\in\mathcal U_0$. In particular, 
  \begin{equation}
    \norm{Q_{UV}^*(\hat P_U, \delta) - Q_{UV}^*(\hat P_U, \delta')} \leq |\delta - \delta'|,
  \end{equation}
  granted that $\norm{\hat P_U - P_U} < \min(\delta, \delta') \leq \bar\delta$.
\end{lemma}

Types are $O(1/n)$-dense in the probability simplex, but the approximating type must also preserve the source marginal and satisfy the typicality constraints. We construct such a type from the optimizer at a slightly smaller tolerance. By Lipschitz continuity of the KL divergence, this gives an $O(1/n)$ gap between $\hat\rho(U^n)$ and $\rho_{\delta_n}(\hat P_U)$, absorbed by the $O(\ln n/n)$ remainder in \eqref{eq:Rneexpansionintro}. For the lemma below, let $\bar n$ be such that $n\delta_n >1$ and $\delta_n < \bar\delta$ for all $n\geq \bar n$; it exists by \Cref{ass:deltaconv}.

\begin{lemma}
  \label{lem:typeapprox}
  Under \Cref{ass:generic,ass:deltaconv}, there exists a constant $\kappa > 0$ such that for all $n\geq \bar n$ and for all $u^n \in \mathcal U^n$ satisfying $\norm{\hat P_U - P_U} < \delta_n - \nicefrac1n$,
  \begin{equation}
    \hat\rho(u^n) \leq \rho_{\delta_n}(\hat P_U) + \frac\kappa n.
  \end{equation}
\end{lemma}

Note that $\delta_n - \nicefrac1n \sim \delta_n$ thanks to \Cref{ass:deltaconv}, and in particular, $\delta_n - \nicefrac1n$ vanishes with $n$ while $n(\delta_n - \nicefrac1n)^2 \to_n \infty$.

\subsection{First-order approximation of $\rho(\hat P_U)$}

Since $\hat P_U$ is close to $P_U$ for large $n$, we bound $\rho_{\delta}(\hat P_U)$ by a first-order expansion around $P_U$. Crucially, its leading terms coincide with the function used in the converse bound \eqref{eq:converseineq}: the same maximum over Lagrange multipliers governs both the random-code achievability analysis and the converse.

\begin{lemma}
  \label{lem:rhoexpansion}
  Under \Cref{ass:generic}, there exist $\kappa' > 0$ such that for all $\delta\in(0,\bar\delta]$ and $\hat P_U\in\Delta(\mathcal U)$ satisfying $\norm{\hat P_U - P_U} < \delta$, the following expansion holds:
  \begin{equation}
    \rho_{\delta}(\hat P_U) \leq R^*(\delta) + \max_{\lambda_U\in\Lambda(\delta)} ~\langle \lambda_U, \hat P_U - P_U \rangle + \kappa' \norm{\hat P_U - P_U}^2.
  \end{equation}
\end{lemma}

\subsection{A multidimensional Berry-Esseen theorem}

In our case of interest, $\Lambda(\delta)$ is typically not a singleton, and thus $\zeta_\delta$ is not a Gaussian random variable and the univariate Berry-Esseen theorem is of no use. Instead, we must resort to a multivariate Berry-Esseen theorem, specifically \cite[Theorem~1.1]{raivc2019multivariate}, using the centered random vectors $\mathds1_{U_t} - P_U \in \mathbb R^{\mathcal U}$ with $t=1,\dots,n$, whose sum is $n (\hat P_U - P_U)$.

\begin{lemma}
  \label{lem:BE}
  Under \Cref{ass:generic}, there exists a constant $C > 0$ such that for all $\delta\in(0,\bar\delta]$, $s\in\mathbb R$ and $n$,
  \begin{equation}
    \left| \mathbb P\!\left[\max_{\lambda_U\in\Lambda(\delta)} ~\langle \lambda_U, \hat P_U - P_U\rangle > s\right] - \mathcal P_\delta(s\sqrt n)\right| \leq \frac{C}{\sqrt{n}}.
  \end{equation}
\end{lemma}
The proof follows from the standard multivariate Berry-Esseen theorem, \cite[Theorem~1.1]{raivc2019multivariate}, modulo a simple normalization of the random vector $\hat P_U - P_U$.

\subsection{Proof of the main result}

\begin{IEEEproof}[Proof of \Cref{thm:mainintro}]
  Fix $n\geq \bar n$, $\epsilon \in (0,1)$ and let for the moment $|\mathcal M| = e^{nR}$ be an integer. The goal is to upper bound the average error probability $\mathbb E[p_C]$. First observe that \eqref{eq:pirhohat}, \Cref{lem:typeapprox,lem:rhoexpansion} together imply that for all $u^n \in \mathcal U^n$ such that $\norm{\hat P_U - P_U} < \theta_n \triangleq \min(\delta_n-1/n, \sqrt{\ln n/2n})$,
\begin{equation}
  \label{eq:together1}
  \frac1n \ln\frac1{\Pi(u^n)} \leq R^*(\delta_n) + \max_{\lambda_U\in\Lambda(\delta_n)} ~\langle \lambda_U, \hat P_U - P_U \rangle + s,
\end{equation}
with $s = \nicefrac{|\mathcal U||\mathcal V| \ln (n+1)}n + \nicefrac{\kappa}n + \kappa' \theta_n^2 = O(\ln n/n)$. As a result,
  with $\gamma = \ln n$ and $s' = s + \nicefrac{\ln\gamma}n = O(\ln n/n)$ for short, %
  \begin{align}
    \mathbb E[p_C]
    &\leq \mathbb E[\exp(-|\mathcal M|\Pi(U^n))] \label{eq:fromlemma1}\\
    &\leq 
    \mathbb P[|\mathcal M|\Pi(U^n) < \gamma] + e^{-\gamma}\label{eq:exp} \\
    &\leq \mathbb P[|\mathcal M|\Pi(U^n) < \gamma, \hat P_U \in \widehat{\mathcal T}^n(U)] \nonumber\\
    &\quad+ \mathbb P[\hat P_U \not\in \widehat{\mathcal T}^n(U)] + \nicefrac1n\label{eq:typornot}\\
    &\leq \mathbb P[R - s' < R^*(\delta_n) + \max_{\lambda_U\in\Lambda(\delta_n)} ~\langle \lambda_U, \hat P_U - P_U\rangle] \nonumber\\ 
    &\quad+2|\mathcal U| e^{-2n\theta_n^2} + \nicefrac{1}{n}\label{eq:together} \\
    &\leq 
    \eta + 
    \mathcal P_{\delta_n}\!\left((R - s' - R^*(\delta_n))\sqrt n\right)\!, \label{eq:postBE}
  \end{align}
  with $\eta = \nicefrac{1}{n} +2|\mathcal U| e^{-2n\theta_n^2} + \nicefrac{C}{\sqrt n} = O(\nicefrac1{\sqrt n} + e^{-2n\delta_n^2})$. Equation \eqref{eq:fromlemma1} follows from \Cref{lem:avgperf}; \eqref{eq:exp} uses the simple bound $\exp(-x) \leq \mathds1_{\{x < \gamma\}} + e^{-\gamma} \mathds1_{\{x \geq \gamma\}}$ for $x \geq 0$; \eqref{eq:typornot} distinguishes whether $\hat P_U \in \widehat{\mathcal T}^n(U)$ or not ($\widehat{\mathcal T}^n(U)$ denoting the set of $\hat P_U$ such that $\norm{\hat P_U-P_U} < \theta_n$); \eqref{eq:together} uses \cite[Lemma~2.12]{csiszar2011information} to upper-bound $\mathbb P[\hat P_U \not\in \widehat{\mathcal T}^n(U)]$, along with \eqref{eq:together1}; \eqref{eq:postBE} is plainly \Cref{lem:BE}.

  If $R$ is large enough that \eqref{eq:postBE} is smaller than $\epsilon$, then $\mathsf R(n,\epsilon) \leq R$. Inverting $\mathcal P_{\delta_n}$, we find the appropriate $R$. 
  With the convention that $\mathcal P_{\delta_n}^{-1}(x) = \infty$ for $x< 0$, %
  \begin{align}
    \mathsf R(n,\epsilon) 
    &\leq R^*(\delta_n) + s' + \frac1{\sqrt n}\mathcal P_{\delta_n}^{-1}(\epsilon - \eta) \\
    &= R^*(\delta_n) + \frac1{\sqrt n}\mathcal P_{\delta_n}^{-1}(\epsilon) + O\!\left(s'+\frac\eta{\sqrt n}\right) \\
    &= R^*(\delta_n) + \frac1{\sqrt n}\mathcal P_{\delta_n}^{-1}(\epsilon) + O\!\left(\frac{\ln n}n +\frac{e^{-2n\delta_n^2}}{\sqrt n}\right).
  \end{align}
  Technically, we should be wary that $e^{nR}$ be an integer, but we can practically ignore this issue for large $n$ as
  \begin{equation}
    \frac1n \ln (e^{nR}+1) \leq R + \frac{e^{-nR}}n \leq R + \frac 1n.%
  \end{equation}

  Regarding the converse, using \eqref{eq:converseineq} and \Cref{lem:BE},
  \begin{equation}
    \mathcal P_{\delta_n}\!\left(\sqrt n(\mathsf R(n,\epsilon)-R^*(\delta_n) + s)\right) 
    < \epsilon + \frac{C+2}{\sqrt n},
  \end{equation}
  where this time $s = |\mathcal U||\mathcal V| \ln(n+1)/n + \ln n/n$. 
  Therefore,
  \begin{align}
    \mathsf R(n,\epsilon) 
    &\geq R^*(\delta_n) - s + \frac1{\sqrt n}\mathcal P_{\delta_n}^{-1}\!\left(\epsilon + \frac{C+2}{\sqrt n}\right) \\
    &= R^*(\delta_n) + \frac1{\sqrt n}\mathcal P_{\delta_n}^{-1}(\epsilon) + O\!\left(\frac{\ln n}{n} \right).
  \end{align}

\end{IEEEproof}

\section*{Use of AI}
GitHub Copilot was used for internal review and to improve the clarity and language of the manuscript. The scientific contributions were developed by the authors, who take full responsibility for the accuracy, integrity, and originality of the paper.

\iffull
\IEEEtriggeratref{15}
\else
\IEEEtriggeratref{13}
\fi
\bibliographystyle{IEEEtran}
\bibliography{bibliofile}
\clearpage

\iffull
\appendix

\subsection{Connections with classical results}
\label{sec:appconnection}

\subsubsection{Lossless compression}

The lossless compression problem corresponds to the coding problem of \Cref{def:achiev} when $\mathcal V = \mathcal U$ and the typicality requirement is replaced by the lossless fidelity criterion
\begin{equation}
  \mathbb P[U^n \neq V^n] \leq \epsilon.
\end{equation}
We denote by $\mathsf R_{\text{lossless}}(n,\epsilon)$ the minimum rate $\frac1n \ln |\mathcal M|$ over all codes satisfying this criterion. For the diagonal target $P_{UV}$ given by $P(u,v)=P(u)\delta_{uv}$, the joint typicality criterion considered in this article additionally requires $U^n$ to be typical. Hence every coordination code for this target (no matter $\delta_n>0$) is also a lossless code, so that
\begin{equation}
  \mathsf R_{\text{lossless}}(n,\epsilon)
  \leq \mathsf R(n,\epsilon).
\end{equation}

The diagonal target satisfies \Cref{ass:generic}. Under the source constraint in \eqref{eq:Rstarintro}, $P_{UV}$ is the only feasible distribution supported on the diagonal, and therefore the unique optimal solution, with $R^*(\delta)=H(U)$ for all $\delta\geq0$. Next, we compute $\Lambda(\delta)$ for $\delta>0$. For any \emph{vector} $Q_{UV} \in \mathbb R^{\mathcal U \times \mathcal V}$ supported on the diagonal and within $\delta>0$ of $P_{UV}$, writing $\imath(u)=\ln 1/P(u)$, the extended KL divergence\footnote{The extended KL divergence is defined as usual (see for instance \cite{csiszar1991least}) through $\Dkl{Q}{P} = \sum_x f(Q(x),P(x))$ with $f(q,p) = q\ln\nicefrac{q}{p} + p - q$ when $p,q>0$, $p$ if $q=0$, $+\infty$ otherwise.} evaluates to
\begin{equation}
  \Dkl{Q_{UV}}{P_UQ_V}
  = \begin{cases}
    \langle \imath_U,Q_U\rangle, & Q_{UV}\geq0,\\
    +\infty, & \text{otherwise}.
  \end{cases}
  \label{eq:losslessdiv}
\end{equation}
With the source constraint written as $P_U-Q_U=0$, the corresponding Lagrangian is thus, for all $Q_{UV} \in \mathbb R^{\mathcal U \times \mathcal V}$ supported on the diagonal within distance $\delta>0$ of $P_{UV}$ and $\lambda_U \in \mathbb R^{\mathcal U}$, 
\begin{align}
  \mathcal L(Q_{UV},\lambda_U)
  &= \Dkl{Q_{UV}}{P_UQ_V}
  + \langle\lambda_U,P_U-Q_U\rangle \\
  &= \begin{cases}
    \langle \imath_U-\lambda_U, Q_U\rangle + \langle \lambda_U, P_U\rangle, & Q_{UV}\geq0,\\
    +\infty, & \text{otherwise}.
  \end{cases}
\end{align}

Then, for all vectors $\lambda_U \in \mathbb R^{\mathcal U}$, $\lambda_U \in \Lambda(\delta)$ if and only if $P_{UV}$ minimizes $\mathcal L(Q_{UV}, \lambda_U)$ over all $Q_{UV} \in \mathbb R^{\mathcal U \times \mathcal V}$ supported on the diagonal within distance $\delta$ of $P_{UV}$, namely, if and only if $\imath_U = \lambda_U$. Therefore, $\Lambda(\delta) = \{\imath_U\}$ for all $\delta>0$, and 
\begin{equation}
  \mathcal P_\delta^{-1}(\epsilon)
  = \sqrt{\mathsf{Var}[\imath(U)]}\,\mathcal Q^{-1}(\epsilon).
\end{equation}
Choosing $\delta_n=\sqrt{\ln n/(4n)}$ satisfies \Cref{ass:deltaconv} and makes $e^{-2n\delta_n^2}/\sqrt n=1/n$. Consequently, the achievability part of \Cref{thm:mainintro} yields
\begin{equation}
  \mathsf R_{\text{lossless}}(n,\epsilon)
  \leq H(U) + \sqrt{\frac{\mathsf{Var}[\imath(U)]}{n}}\,
  \mathcal Q^{-1}(\epsilon) + O\!\left(\frac{\ln n}{n}\right).
  \label{eq:losslessach}
\end{equation}

For the converse inequality, we note that the lossless fidelity criterion is equivalent to the typicality criterion with $\delta=1$. As argued above, the program \eqref{eq:Rstarintro} has value $R^*(1) = H(U)$, Lagrange multiplier set $\Lambda(1) = \{\imath_U\}$ and thus
\begin{equation}
  \mathcal P_1^{-1}(\epsilon)
  = \sqrt{\mathsf{Var}[\imath(U)]}\,\mathcal Q^{-1}(\epsilon).
\end{equation}
The arguments for the converse result of \Cref{thm:mainintro} then apply directly. Specifically, applying \Cref{lem:genconverse} with threshold $\gamma = |\mathcal U|^2 \ln(n+1)/n + \ln n/n$ and $\phi(\hat P_U) = H(U) + \langle \imath_U, \hat P_U - P_U\rangle$, we obtain
\begin{equation}
  \mathbb P[H(U) + \langle \imath_U, \hat P_U - P_U\rangle \geq \mathsf R_{\text{lossless}}(n,\epsilon) + \gamma] \leq \epsilon + \frac1n.
\end{equation}
If $\mathsf{Var}[\imath(U)]>0$, the scalar Berry--Esseen theorem applied to $\imath(U_1),\dots,\imath(U_n)$ yields, for some constant $C>0$,
\begin{equation}
  \mathcal Q\!\left(\sqrt{\frac{n}{\mathsf{Var}[\imath(U)]}}\,
  (\mathsf R_{\text{lossless}}(n,\epsilon) - H(U) + \gamma)\right)
  \leq \epsilon + \frac1n + \frac C{\sqrt n}.
\end{equation}
Inverting and rearranging, for $n$ large enough,
\begin{align}
  &\mathsf R_{\text{lossless}}(n,\epsilon) \\
  &\quad\geq H(U) + \sqrt{\frac{\mathsf{Var}[\imath(U)]}{n}}\,\mathcal Q^{-1}\!\left(\epsilon + \frac1n + \frac C{\sqrt n}\right) - \gamma \\
  &\quad= H(U) + \sqrt{\frac{\mathsf{Var}[\imath(U)]}{n}}\,\mathcal Q^{-1}(\epsilon) - O\!\left(\frac{\ln n}{n}\right).
\end{align}
If $\mathsf{Var}[\imath(U)]=0$, then $\imath(U)=H(U)$ almost surely. The preceding converse probability bound therefore implies $\mathsf R_{\text{lossless}}(n,\epsilon)+\gamma>H(U)$ for $n$ large enough that $\epsilon+1/n<1$. In both cases,
\begin{equation}
  \mathsf R_{\text{lossless}}(n,\epsilon)
  \geq H(U) + \sqrt{\frac{\mathsf{Var}[\imath(U)]}{n}}\,
  \mathcal Q^{-1}(\epsilon) - O\!\left(\frac{\ln n}{n}\right).
  \label{eq:losslessconv}
\end{equation}
Together, \eqref{eq:losslessach} and \eqref{eq:losslessconv} recover the lossless compression expansion.

\subsubsection{Lossy compression}

Let $d\colon\mathcal U\times\mathcal V\to\mathbb R$ be a distortion measure and define, overloading the notation,
\begin{equation}
  d(u^n,v^n) \triangleq \frac1n\sum_{t=1}^n d(u_t,v_t)
\end{equation}
The lossy fidelity criterion is $\mathbb P[d(U^n,V^n)>D]\leq\epsilon$. Denote by $\mathsf R_D(n,\epsilon)$ the minimum rate of an $(n,R)$-code satisfying it. Its single-letter counterpart to \eqref{eq:Rstarintro} is
\begin{subequations}
  \label{eq:lossyrd}
  \begin{align}
    R^*(D) \triangleq {} &\min_{Q_{UV}}
  &&\Dkl{Q_{UV}}{P_UQ_V} \\
  &\text{ s.t.}&&Q_U=P_U,\\
  & && \langle d_{UV},Q_{UV}\rangle\leq D.
\end{align}
\end{subequations}
Assume that $D\in (D_{\min},D_{\max})$, where
\begin{align}
D_{\min}&\triangleq\sum_{u\in \mathcal U} P(u)\min_{v\in\mathcal V} d(u,v),\\
D_{\max}&\triangleq \min_{v\in\mathcal V} \sum_{u\in\mathcal U} P(u)d(u,v). 
\end{align}
The distortion constraint is strictly feasible. Moreover, $R^*(D)$ is differentiable on $(D_{\min},D_{\max})$. Thus the multiplier $\beta=-\frac{\mathrm d}{\mathrm dD}R^*(D)>0$ is unique, although there may be multiple optimal solutions.

Let $P^*_{UV}$ be an optimal solution of \eqref{eq:lossyrd}. We work over all vectors $Q_{UV}\in\mathbb R^{\mathcal U\times\mathcal V}$ using the extended KL divergence defined above, and rewrite the constraints as $P_U-Q_U=0$ and $\langle d_{UV}-D,Q_{UV}\rangle\leq0$. Let $\Lambda(D)$ be the set of source multipliers $\lambda_U$ associated with $P^*_{UV}$.

The optimality conditions \cite[Sec.~13.7]{cover1991elements} are:
\begin{enumerate}
  \item Feasibility of $P^*_{UV}$.
  \item Rectangularity of its support: $\supp P^*_{UV} = \mathcal U \times \supp P^*_V$.
  \item Existence of KKT multipliers $\lambda_U \in \mathbb R^{\mathcal U}$ for the source constraint and $\beta\geq0$ for the distortion constraint such that, for all $(u,v)\in\supp P^*_{UV}$,
  \begin{equation}
    \ln\frac{P^*(u,v)}{P(u)P^*(v)} + \beta (d(u,v) - D) = \lambda(u),
  \end{equation}
  and, for all $v \not\in \supp P^*_V$,
  \begin{equation}
    \sum_{u\in\mathcal U} P(u)\exp(\lambda(u)-\beta(d(u,v)-D)) \leq 1.
  \end{equation}
  \item Complementary slackness:
  \begin{equation}
    \beta \, \langle d_{UV}-D,P^*_{UV}\rangle = 0.
  \end{equation}
\end{enumerate}

If $\lambda_U$ is a Lagrange multiplier, then the first of the KKT conditions implies that for all $(u,v) \in \supp P^*_{UV}$,
\begin{equation}
  P^*(v) \exp(\beta (D-d(u,v))) = P^*(v|u) \exp(-\lambda(u)).
\end{equation}
Summing over $v\in\supp P_V^*$, we obtain,
\begin{equation}
  \sum_{v\in \mathcal V} P^*(v) \exp(\beta (D-d(u,v))) = \exp(-\lambda(u)),
\end{equation}
thus,
\begin{equation}
  \lambda(u) = \ln \frac1{\sum_{v\in \mathcal V} P^*(v) \exp(\beta (D-d(u,v)))}.
\end{equation}
This is precisely the tilted information of Kostina and Verd\'u \cite[Definition~6]{kostina2012fixed}. As a result, the set of Lagrange multipliers $\Lambda(D)$ is precisely the singleton $\{\jmath^D_U\}$, where $\jmath^D_U$ denotes the tilted information, i.e., $\jmath^D(u) = \lambda(u)$ with the above expression.

Averaging the first KKT condition under $P^*_{UV}$ and using complementary slackness gives $\langle\jmath_U^D,P_U\rangle=R^*(D)$. Since $\jmath_U^D\in\Lambda(D)$, every distortion-feasible probability distribution $Q_{UV}$ satisfies
\begin{equation}
  \begin{aligned}
    \Dkl{Q_{UV}}{P_UQ_V}
    &\geq R^*(D)+\langle\jmath_U^D,Q_U-P_U\rangle\\
    &=\langle\jmath_U^D,Q_U\rangle.
  \end{aligned}
\end{equation}
The proof of \Cref{lem:genconverse} applies unchanged when the typicality set is replaced by the set of distortion-feasible distributions $\{Q_{UV}\in\Delta(\mathcal U\times\mathcal V):\langle d_{UV},Q_{UV}\rangle\leq D\}$. With $\phi(Q_U)=\langle\jmath_U^D,Q_U\rangle$, the preceding inequality gives $\Gamma\geq0$. Hence, with $\gamma=(|\mathcal U||\mathcal V|\ln(n+1)+\ln n)/n$,
\begin{equation}
  \mathbb P\!\left[\frac1n\sum_{t=1}^n\jmath^D(U_t)
  \geq \mathsf R_D(n,\epsilon)+\gamma\right]
  \leq \epsilon+\frac1n.
  \label{eq:lossyprebe}
\end{equation}
If $\mathsf{Var}[\jmath^D(U)]>0$, the scalar Berry--Esseen theorem applied to \eqref{eq:lossyprebe}, followed by inversion as in the lossless case, yields, for fixed $\epsilon\in(0,1)$,
\begin{equation}
  \mathsf R_D(n,\epsilon)\geq R^*(D)
  +\sqrt{\frac{\mathsf{Var}[\jmath^D(U)]}n}\,\mathcal Q^{-1}(\epsilon)
  -O\!\left(\frac{\ln n}{n}\right).
  \label{eq:lossyconverse}
\end{equation}
If $\mathsf{Var}[\jmath^D(U)]=0$, \eqref{eq:lossyprebe} instead implies $\mathsf R_D(n,\epsilon)+\gamma>R^*(D)$ for sufficiently large $n$, so \eqref{eq:lossyconverse} still holds. This recovers the \emph{converse part} of the Gaussian approximation in \cite{kostina2012fixed}. 

No lossy achievability claim follows here from \Cref{thm:mainintro}. Nonetheless, the arguments deployed in the proof of the achievability part of \Cref{thm:mainintro}---quantifying the average probability of error of a random codebook through the method of types, relaxing the type constraint, leveraging a type approximation and a first order characterization of $\rho$, and a Berry--Esseen theorem---can all plausibly be adapted to establish the missing achievability result.

\subsection{A Lipschitz property of $\mathcal P_\delta^{-1}$}

Recall, for any $\eta\in[0,1]$, the definition of $\mathcal P_\delta^{-1}(\eta)$ is given by
\begin{equation}
  \mathcal P^{-1}_{\delta}(\eta) = \inf~\{r \in \mathbb R : \mathcal P_{\delta}(r) \leq \eta\}.
\end{equation}
This definition has been set precisely so that we have the following characterization. Throughout the proofs, we naturally extend $\mathcal P_\delta,\mathcal Q \colon [-\infty,\infty] \to [0,1]$ with $\mathcal P_\delta(-\infty) = \mathcal Q(-\infty) = 1$ and $\mathcal P_\delta(\infty) = \mathcal Q(\infty) = 0$.

\begin{lemma}
  \label{lem:quantile}
  For all $\delta>0$, for all $r\in[-\infty,\infty]$ and $\eta\in[0,1]$,
  \begin{equation}
    \mathcal P_\delta(r) \leq \eta \iff r \geq \mathcal P_\delta^{-1}(\eta).
  \end{equation}
\end{lemma}

\begin{IEEEproof}[Proof of \Cref{lem:quantile}]
  This equivalence holds trivially when $r = \infty$ (the left-hand side reads $0\leq\eta$ and the right-hand side reads $\infty \geq \mathcal P_\delta^{-1}(\eta)$, so that both sides are always true). For $r \in [-\infty,\infty)$, it is clear that if $\mathcal P_\delta(r) \leq \eta$, by definition $r \geq \mathcal P_\delta^{-1}(\eta)$. Moreover, if $\infty > r \geq \mathcal P_\delta^{-1}(\eta)$, there exists a nonincreasing sequence $(r_n)$ converging to $\bar r = \mathcal P^{-1}_\delta(\eta) \leq r$ (which may be equal to $-\infty$) such that $\mathcal P_\delta(r_n) \leq \eta$ for all $n$, whence
  \begin{align}
    \mathcal P_\delta(r)
    &= \mathbb P[\zeta_\delta > r]
    \leq \mathbb P[\zeta_\delta > \bar r] = \lim_{n\to\infty} \mathbb P[\zeta_\delta > r_n] \\
    &= \lim_{n\to\infty} \mathcal P_\delta(r_n) \leq \eta,
  \end{align}
  where we have used the $\sigma$-additivity of  $\mathbb P$. 
\end{IEEEproof}

\begin{proposition}
  \label{prop:Pdeltaprops2}
  For all $\delta>0$, for all $\epsilon,\eta\in(0,1)$,
  \begin{equation}
    |\mathcal P_\delta^{-1}(\epsilon) - \mathcal P_\delta^{-1}(\eta)| \le \sqrt{V(\delta)} \, |\mathcal Q^{-1}(\epsilon) - \mathcal Q^{-1}(\eta)|.
  \end{equation}
\end{proposition}

\begin{IEEEproof}[Proof of \Cref{prop:Pdeltaprops2}]
  Let us first normalize $Z_U$: define $\tilde{Z}_U = (\diag P_U)^{-1/2} Z_U$. It is a centered normal vector with covariance $I_{\mathcal U} - w_Uw_U^\top$ where $w(u) = \sqrt{P(u)}$ is a unit vector ($\norm{w_U}_2 = 1$). The covariance is thus a projection onto $w_U^\perp$, the subspace orthogonal to $w_U$. In other words, seeing $\tilde Z_U$ as a random vector in $w_U^\perp$ (which inherits the dot product $\langle \cdot,\cdot\rangle$ from $\mathbb R^{\mathcal U}$), it has a standard Gaussian distribution. Let $\gamma$ denote the Gaussian measure on $w_U^\perp$.

  Define the map
  \begin{equation}
    f \colon \tilde y_U \in w_U^\perp \mapsto \max_{\lambda_U \in \Lambda(\delta)}~\langle\lambda_U, (\diag P_U)^{\nicefrac12}\tilde y_U\rangle.
  \end{equation}
  It is convex, positively homogeneous, upper-bounded by $\sqrt{V(\delta)} \,\norm{\cdot}_2$, and $\sqrt{V(\delta)}$-Lipschitz continuous with respect to the Euclidean norm. Indeed, convexity and positive homogeneity are immediate from the definition. Moreover, for all $\tilde y_U \in w_U^\perp$, since $(\diag P_U)^{\nicefrac12}\tilde y_U \in \mathds1_U^\perp$,
  \begin{align}
    f(\tilde y_U)
    &= \max_{\lambda_U \in \Lambda(\delta)} ~\langle\lambda_U, (\diag P_U)^{\nicefrac12}\tilde y_U\rangle \\
    &= \max_{\lambda_U \in \Lambda(\delta)} ~\langle\lambda_U-\langle\lambda_U, P_U\rangle \mathds1_U, (\diag P_U)^{\nicefrac12}\tilde y_U\rangle \\
    &\leq \max_{\lambda_U \in \Lambda(\delta)} ~\sqrt{\mathsf{Var}[\lambda(U)]} \,\norm{\tilde y_U}_2 \\
    &= \sqrt{V(\delta)} \,\norm{\tilde y_U}_2, \label{eq:maxdeltaleqnorm}
  \end{align}
  by Cauchy-Schwarz inequality, thanks to the fact that for $\lambda_U \in \Lambda(\delta)$, 
  \begin{equation}
    \norm{(\diag P_U)^{\nicefrac12} (\lambda_U - \langle\lambda_U, P_U\rangle \mathds1_U)}_2 = \sqrt{\mathsf{Var}[\lambda(U)]}.
  \end{equation}
  Thanks to the sublinearity of $f$ (a consequence of convexity and positive homogeneity), for $\tilde y_U, \tilde z_U \in w_U^\perp$, 
  \begin{equation}
    f(\tilde z_U) - f(\tilde y_U) \leq f(\tilde z_U - \tilde y_U) \leq \sqrt{V(\delta)} \, \norm{\tilde z_U - \tilde y_U}_2.
  \end{equation}
  
  The point of this definition is that $\zeta_\delta = f(\tilde Z_U)$, hence
  \begin{equation}
    \label{eq:Pdeltaequals}
    \mathcal P_{\delta}(r) = \mathbb P[f(\tilde Z_U) > r] = 1 - \gamma(K_r),
  \end{equation}
  where $K_r \triangleq \{\tilde y_U \in w_U^\perp : f(\tilde y_U) \leq r\}$. Using the Lipschitz-continuity of $f$, for all $r\in[-\infty,\infty]$ and $\nu>0$,
  \begin{equation}
    K_r + \,\nu B
    \subset K_{r+\sqrt{V(\delta)} \nu},
  \end{equation}
  where $B$ denotes the closed Euclidean unit ball in $w_U^\perp$. 
  The Gaussian isoperimetric inequality \cite[Eq.~(1.6)]{ledoux2006isoperimetry} then gives
  \begin{align}
    \Phi^{-1}\!\left(\gamma\!\left(K_{r+\sqrt{V(\delta)} \nu}\right)\right) 
    &\ge \Phi^{-1}(\gamma(K_{r} + \nu B)) \\
    &\ge \Phi^{-1}(\gamma(K_{r})) + \nu,
  \end{align}
  where $\Phi$ is the standard Gaussian CDF (with our notation, $\Phi(x) = 1-\mathcal Q(x)$ for $x\in\mathbb R$, and $\mathcal Q^{-1}(1-\eta) = \Phi^{-1}(\eta)$ for $\eta\in(0,1)$), and where both sides may be positive or negative infinity. In other words,
  \begin{equation}
    \mathcal Q^{-1}(\mathcal P_{\delta}(r+\sqrt{V(\delta)}\nu)) \geq \mathcal Q^{-1}(\mathcal P_{\delta}(r)) + \nu.
  \end{equation}

  All in all, for all $r\in[-\infty,\infty]$ and $\nu>0$,
  \begin{equation}
    h\!\left(r+\sqrt{V(\delta)}\nu\right) \geq h(r) + \nu,
  \end{equation}
  with $h \triangleq \mathcal Q^{-1} \circ \mathcal P_\delta$. Define now $\psi = \mathcal P_{\delta}^{-1} \circ \mathcal Q$. For every $r,s\in[-\infty,\infty]$,
  \begin{align}
    h(r) \geq s 
    &\iff \mathcal P_\delta(r) \leq \mathcal Q(s) \\
    &\iff r \geq \psi(s).
  \end{align}
  The first equivalence simply holds thanks to the convention by inverting the decreasing bijection $\mathcal Q \colon [-\infty,\infty] \to [0,1]$. The second one is \Cref{lem:quantile}. In particular, $h(\psi(s)) \geq s$ for all $s$, hence $\psi$ is nondecreasing: for $s\leq s'$, $h(\psi(s')) \geq s' \geq s$, thus $\psi(s') \geq \psi(s)$.
  
  Take now $s<s'$ and set $r = \psi(s)$, $\nu=s'-s$. We have,
  \begin{equation}
    h\!\left(\psi(s)+\sqrt{V(\delta)}\nu\right) \geq h(\psi(s)) + \nu \geq s + \nu = s'.
  \end{equation}
  Therefore,
  \begin{equation}
    \psi(s)+\sqrt{V(\delta)}\nu \geq \psi(s') \geq \psi(s),
  \end{equation}
  that is, having noted that $\psi$ only takes finite values for real arguments (since $\mathcal P_\delta^{-1}(\eta) = \infty$ implies $\eta \leq \inf_{r\in\mathbb R} \mathcal P_\delta(r) = 0$, and $\mathcal P_\delta^{-1}(\eta) = -\infty$ implies $\eta\geq\sup_{r\in\mathbb R} ~\mathcal P_\delta(r) = 1$),
  \begin{equation}
    |\psi(s') - \psi(s)| \leq \sqrt{V(\delta)}\nu = \sqrt{V(\delta)} \,|s'-s|.
  \end{equation}
  Hence, for all $\eta,\epsilon \in (0,1)$,
  \begin{equation}
    |\mathcal P^{-1}_\delta(\epsilon) - \mathcal P^{-1}_\delta(\eta)| \leq \sqrt{V(\delta)} \,|\mathcal Q^{-1}(\epsilon)-\mathcal Q^{-1}(\eta)|.
  \end{equation}

\end{IEEEproof}

\subsection{Equivalence between $\mathcal P_{\delta}^{-1}$ and $\mathcal Q^{-1}$}

\begin{IEEEproof}[Proof of \Cref{prop:largest_variance}]
  If $V(\delta)=0$, $\zeta_\delta=0$, $\mathcal P_\delta^{-1}(\epsilon)=0$, and there is nothing to prove. Assume henceforth that $V(\delta) > 0$. It implies that $k = |\mathcal U| -1 \geq 1$.
  
  The left inequality is immediate. Take $\lambda_U\in\Lambda(\delta)$ with $\mathsf{Var}[\lambda(U)] = V(\delta)$ (recalling $\Lambda(\delta)$ is compact). For all $\delta>0$ and $r\in\mathbb R$, we have
  \begin{equation}
    \mathcal P_\delta(r) 
    \geq \mathbb P\left[\langle\lambda_U,Z_U\rangle > r\right]
    = \mathcal Q\!\left(\frac{r}{\sqrt{V(\delta)}}\right),
  \end{equation} 
  since 
  \begin{align}
    \mathsf{Var}[\langle\lambda_U,Z_U\rangle] 
    &= \langle \lambda_U, \Sigma_U \lambda_U \rangle \\
    &= \sum_{u\in\mathcal U} P(u) \lambda(u)^2 - \left(\sum_{u\in\mathcal U} P(u) \lambda(u)\right)^2 \\
    &= \mathsf{Var}[\lambda(U)] = V(\delta).
  \end{align}
  With $r = \sqrt{V(\delta)} \,\mathcal Q^{-1}(\eta)$ where $\eta \in (\epsilon,1)$, this gives
  \begin{equation}
    \mathcal P_\delta\!\left(\sqrt{V(\delta)} \,\mathcal Q^{-1}(\eta)\right) \geq \eta > \epsilon.
  \end{equation}
  Therefore, by \Cref{lem:quantile},
  \begin{equation}
    \sqrt{V(\delta)} \,\mathcal Q^{-1}(\eta) < \mathcal P_\delta^{-1}(\epsilon).
  \end{equation}
  Letting $\eta\to\epsilon$, we obtain the coveted lower bound.

  For the other inequality, we recall from the proof of \Cref{prop:Pdeltaprops2} (see \eqref{eq:Pdeltaequals}) that
  \begin{equation}
    \mathcal P_{\delta}(r) = \mathbb P[f(\tilde Z_U) > r],
  \end{equation}
  where $\tilde Z_U = (\diag P_U)^{-\nicefrac12} Z_U$ is a standard normal vector in $w_U^\perp$, 
  and (see \eqref{eq:maxdeltaleqnorm}) that
  \begin{equation}
    f(\tilde z_U) \leq \sqrt{V(\delta)} \, \norm{\tilde z_U}_2.
  \end{equation}
  As a result,
  \begin{equation}
    \mathcal P_\delta(r) 
    \leq \mathbb P\left[\norm{\tilde Z_U}_2 > \frac{r}{\sqrt{V(\delta)}}\right] 
    = \mathcal Q_k\!\left(\frac{r}{\sqrt{V(\delta)}}\right),
  \end{equation}
  as $\norm{\tilde Z_U}_2$ has a $\chi(k)$ distribution, since $\tilde Z_U$ is a standard normal vector in the $k$-dimensional subspace orthogonal to $w_U$. 
  Using \Cref{lem:quantile}, we can invert the relationship to obtain an inequality in terms of quantiles:
  \begin{equation}
    r \geq \mathcal P_\delta^{-1}\!\left(\mathcal Q_{k}\!\left(\frac{r}{\sqrt{V(\delta)}}\right)\right),
  \end{equation}
  and the stated inequality follows with $r =\sqrt{V(\delta)} \,\mathcal Q^{-1}_k(\epsilon)$.

  \medskip

  For the estimation, let $L=\ln(1/\epsilon)$, $s=\sqrt{2L}$, $x=\mathcal Q_k^{-1}(\epsilon)$ and $x'=\mathcal Q^{-1}(\epsilon)$. The stake is to establish that $x = x' + O(\nicefrac{\ln x'}{x'})$. We first claim that, as $\epsilon\to0$,
  \begin{equation}
    x=s + (k-2)\frac{\ln s}{s} + O\!\left(\frac1s\right).
  \end{equation}

  Letting $a=k/2$ for convenience, we have $\mathcal Q_k(r)=\Gamma(a,r^2/2)/\Gamma(a)$ for all $r\geq0$ (where $\Gamma(\cdot,\cdot)$ is the upper incomplete gamma function), hence $y\triangleq x^2/2$ satisfies $\Gamma(a,y)=\epsilon\Gamma(a)$. Since $\Gamma(a,\cdot)$ is continuous and strictly decreasing, $y\to\infty$ as $\epsilon\to0$. By \cite[Equation~8.11.2]{NIST:DLMF}, $\Gamma(a,y)=y^{a-1}e^{-y}\bigl(1+O(1/y)\bigr)$, hence
  \begin{equation}
    \epsilon\Gamma(a)=y^{a-1}e^{-y} (1+O(1/y)).
  \end{equation}
  Taking logarithms,
  \begin{equation}
    y = L+(a-1)\ln y + O(1).
  \end{equation}
  As $\ln y=o(y)$, $y\sim L$, hence $\ln y=\ln L+o(1)$. Substituting back,
  \begin{equation}
    y=L+(a-1)\ln L+O(1),
  \end{equation}
  namely,
  \begin{align}
    x^2
    &=s^2+2(k-2)\ln s+O(1).
  \end{align}
  As $s\to\infty$, $\ln s/s^2 = O(1/s)$, hence
  \begin{equation}
    x = s + (k-2)\frac{\ln s}{s} + O\!\left(\frac1s\right).
  \end{equation}
  
  Finally, note that $\mathcal Q_1(r) = 2 \mathcal Q(r)$ for all $r\geq0$, so that
  \begin{equation}
    x' = s' - \frac{\ln s'}{s'} + O\!\left(\frac1s'\right).
  \end{equation}
  with $s' = \sqrt{2\ln(\nicefrac1{2\epsilon})} = \sqrt{s^2-2\ln 2} = s + O(1/s)$. Whence,
  \begin{align}
    x'
    &= s + O(1/s) - \frac{\ln s + \ln(1+o(1))}{s (1 + O(1/s^2))} + O\!\left(\frac1{s (1+o(1))}\right)\\
    &= s - \frac{\ln s}{s} + O\!\left(\frac1s\right).
  \end{align}
  Therefore,
  \begin{equation}
    x - x' = (k-1)\frac{\ln s}{s} + O\!\left(\frac1s\right)
  \end{equation}
  Now,
  \begin{align}
    \frac{\ln x'}{x'} - \frac{\ln s}{s}
    &= \frac{\ln s +O(\ln s/s^2)}{s(1+O(\ln s/s^2))} - \frac{\ln s}{s} \\
    &= \frac{\ln s}s \left(1+O\left(\frac{\ln s}{s^2}\right)\right) - \frac{\ln s}{s} \\
    &= O\left(\frac1s\right).
  \end{align}
  Therefore,
  \begin{equation}
    x - x' = (k-1)\frac{\ln x'}{x'} + O\!\left(\frac1{x'}\right).
  \end{equation}
  This is in fact stronger than the inequality stated.
\end{IEEEproof}

\subsection{About the solution $Q^*(\hat P_U,\delta)$}

\begin{IEEEproof}[Proof of \Cref{lem:qstar}]
  Let $\delta\in(0,\bar\delta]$ and $\hat P_U$ such that $\norm{\hat P_U - P_U} < \delta$.
  
  Uniqueness is guaranteed by the strict convexity of the objective function \eqref{eq:rhoobjective}. The rest of the proof consists in checking that the candidate solution $Q_{UV}^*(\hat P_U,\delta)$ satisfies the KKT conditions. %
  
  The sufficient KKT conditions can be precisely reduced to: $Q_{UV}$ feasible is an optimal solution if there exists $\lambda_U\in\mathbb R^{\mathcal U}$ such that for all $(u,v) \in \mathcal F$,
  \begin{equation}
    \ln \frac{Q(u,v)}{\hat P(u)P^*(\delta)(v)} \begin{cases}
      \geq \lambda_u, &\!\text{if } Q(u,v) = P(u,v)-\delta \\
      = \lambda_u, &\!\text{if } |Q(u,v) - P(u,v)| < \delta \\
      \leq \lambda_u, &\!\text{if } Q(u,v) = P(u,v)+\delta.
    \end{cases}
  \end{equation}
  With $Q_{UV} = Q_{UV}^*(\hat P_U, \delta)$ (which is feasible by design, under the assumption that $\norm{\hat P_U - P_U} < \delta$), there is at most one value $v$ for each $u$ such that $Q(u,v)$ is not on the boundary, i.e., $|Q(u,v) - P(u,v)| < \delta$.  Moreover, the values for $u\in\mathcal U$ fixed and $v\in\mathcal V_u$ follow the same strict order as that given by $P(u|v)$. Therefore there exists $\lambda_U$ satisfying the condition (for instance, $\lambda_u = \ln (Q^*(\hat P_U,\delta)(u,v^\bullet_u)/\hat P(u)P^*(\delta)(v^\bullet_u))$ with $v^\bullet_u = v^=_u$ when $u\in\mathcal U_1$, and $v^\bullet_u = v^\pm_u$ when $u\in\mathcal U_0$ according to the sign of $\hat P(u)-P(u)$). Therefore $Q^*_{UV}(\hat P_U, \delta)$ satisfies the KKT conditions and is thus optimal.

  The $1$-Lipschitz continuity follows immediately from the closed-form expression of $Q^*_{UV}(\hat P_U, \delta)$.
\end{IEEEproof}

\subsection{The type approximation}

\begin{IEEEproof}[Proof of \Cref{lem:typeapprox}]
  In the following, we fix $n\geq \bar n$ and $u^n \in \mathcal U^n$ such that $\norm{\hat P_U - P_U} < \delta_n - \nicefrac1n$. We also let $n_u = N(u|u^n)$ denote the number of occurrences of $u$ in $u^n$ for short.

  In this proof, we will want to approximate distributions $Q_{UV}$ with types $T_{UV}$ with same $U$-marginal (granted $Q_U = \hat P_U$) and support included in $\supp Q_{UV} = \mathcal F$. To do this, we can set $T(u) = Q(u) = n_u/n$ and
  \begin{equation}
    T(v|u) = \frac{\lfloor n Q(u,v)\rfloor + \epsilon_{uv}}{n_u},
  \end{equation}
  with $\epsilon \in \{0,1\}^{\mathcal F} \times \{0\}^{\mathcal U\times\mathcal V\setminus\mathcal F}$ to be adjusted. There definitely exists a choice of such $\epsilon$ satisfying $\sum_v T(v|u) = 1$ for all $u \in \mathcal U$ since
  \begin{equation}
    0 \leq n_u - \sum_{v\in\mathcal V} \lfloor n Q(u,v)\rfloor \leq |\mathcal V_u|,
  \end{equation}
  and the middle term is an integer. With this definition, $T_{UV}$ is an $n$-type with support included in $\mathcal F$ and $U$-marginal $T_U = Q_U$, satisfying
  \begin{align}
    \norm{T_{UV} - Q_{UV}}
    &\leq \max_{u\in\mathcal U} ~Q(u) \max_{v\in \mathcal V_u} ~|T(v|u) - Q(v|u)| \\
    &\leq \frac1n.
  \end{align}

  Using this very same procedure, as $n\delta_n > 1$, we may define $T_{UV}$ an $n$-type approximating $Q^*_{UV}(\hat P_U, \delta_n-\nicefrac1n)$ with the same $U$-marginal and support included in $\mathcal F$. By the above analysis and the triangle inequality, $T_{UV}$ is a feasible point of \eqref{eq:rhohat}, therefore
  \begin{equation}
    \hat\rho(u^n)
    \leq \Dkl{T_{UV}}{\hat P_UP_V^*(\delta_n)}.
  \end{equation}
  This can be translated into an inequality involving $\rho_{\delta_n}(\hat P_U) = \Dkl{Q^*_{UV}(\hat P_U, \delta_n)}{\hat P_UP_V^*(\delta_n)}$, through a Lipschitz continuity argument. 
  
  Indeed, we know that $\norm{T_{UV} - Q^*_{UV}(\hat P_U, \delta_n-\nicefrac1n)} \leq \frac1n$, and from \Cref{lem:qstar} that $\norm{Q^*_{UV}(\hat P_U, \delta_n) - Q^*_{UV}(\hat P_U, \delta_n-\nicefrac1n)} \leq \frac1n$ as well. By the triangle inequality,
  \begin{equation}
    \norm{T_{UV} - Q^*_{UV}(\hat P_U, \delta_n)} \leq \frac2n.
  \end{equation}

  Now, since $\nicefrac1n \leq \delta_n \leq \nicefrac p4$ (where $p>0$ denotes the smallest nonzero mass of $P_{UV}$), for all $(u,v) \in \mathcal F$ it holds that $\hat P(u), ~P^*(\delta_n)(v), ~Q^*(\hat P_U,\delta_n)(u,v), ~T(u,v) \geq \nicefrac p4$, and thus
  \begin{align}
    \hat\rho(u^n)
    &\leq \Dkl{T_{UV}}{\hat P_UP_V^*(\delta_n)} \\
    &= \sum_{(u,v)\in\mathcal F} T(u,v) \ln \frac{T(u,v)}{\hat P(u) P^*(\delta_n)(v)} \\
    &\leq \sum_{(u,v)\in\mathcal F} Q^*_{UV}(\hat P_U, \delta_n)(u,v) \ln \frac{Q^*_{UV}(\hat P_U, \delta_n)(u,v)}{\hat P(u) P^*(\delta_n)(v)}\\
    &\quad+\norm{T_{UV} - Q^*_{UV}(\hat P_U, \delta_n)} \cdot |\mathcal F| \left( 1 + 2\ln\frac4p\right)\\
    &\leq \rho_{\delta_n}(\hat P_U) + \frac{\kappa}n
  \end{align}
  thanks to the mean value theorem for the functions $x \mapsto x \ln (x/y)$ for fixed $y>0$ (which have derivative $1 + \ln(x/y)$), where we let
  \begin{equation}
    \kappa = 2|\mathcal F| \left( 1 + 2\ln\frac4p\right).
  \end{equation}
\end{IEEEproof}

\subsection{Identifying the first-order behavior of $\hat \rho_\delta$}

\begin{IEEEproof}[Proof of \Cref{lem:rhoexpansion}]
  First of all, for $\delta \in (0,\bar\delta]$ fixed,
  \begin{align}
    \rho_\delta(\hat P_U) 
    &= \Dkl{Q^*_{UV}(\hat P_U, \delta)}{\hat P_U P_V^*(\delta)} \\
    &= \Dkl{Q^*_{UV}(\hat P_U, \delta)}{P_U P_V^*(\delta)} - \Dkl{\hat P_U}{P_U} \\
    &\leq \Dkl{Q^*_{UV}(\hat P_U, \delta)}{P_U P_V^*(\delta)}.
  \end{align}
  Letting $z_u = \hat P(u) - P(u)$ and $f(x,y) = x \ln (x/y)$ for short,
  \begin{align}
    &\rho_\delta(\hat P_U) - \rho_\delta(P_U) \nonumber\\
    &\leq \sum_{u \in \mathcal U_0} f(P(u,v^>_u) - \delta + \max(0,z_u),P(u)P^*(\delta)(v^>_u)) \\
    &\qquad- f(P(u,v^>_u) - \delta,P(u)P^*(\delta)(v^>_u)) \\
    &\qquad+ f(P(u,v^<_u) + \delta + \min(0,z_u),P(u)P^*(\delta)(v^<_u)) \\
    &\qquad- f(P(u,v^<_u) + \delta,P(u)P^*(\delta)(v^<_u)) \\
    &\quad+\sum_{u \in \mathcal U_1} f(P(u,v^=_u) + z_u, P(u) P^*(\delta)(v^=_u)) \\
    &\qquad - f(P(u,v^=_u), P(u) P^*(\delta)(v^=_u)).
  \end{align}
  Using Taylor's theorem with the Lagrange form of the remainder on $x\mapsto f(x,y)$,
  \begin{align}
    &|f(x+z,y) - f(x,y) - f'(x,y) z| \nonumber \\
    &\quad=|f(x+z,y) - f(x,y) - (1+\ln(x/y)) z| \\
    &\quad= \frac{1}{2} |f''(\xi,y)| z^2 \\
    &\quad\leq \frac{z^2}{2 \min(x,x+z)}.
  \end{align}
  for some $\xi$ between $x$ and $x+z$, whenever $x,y,x+z>0$.

  We should now point out at this stage that we have $P^*_{UV}(\delta)=Q^*_{UV}(P_U,\delta)$ (hence $\rho_\delta(P_U) = R^*(\delta)$)---this is immediate from the closed-form expressions---and
  \begin{equation}
    \Lambda(\delta) = \prod_{u \in \mathcal U} [i_{u,v_u^<}(\delta), i_{u,v_u^>}(\delta)],
  \end{equation}
  where we have defined, for the sake of convenience,
  \begin{equation}
    i_{uv}(\delta) = \ln \frac{P^*(\delta)(u,v)}{P(u)P^*(\delta)(v)},
  \end{equation}
  and $v_u^<, v_u^> \triangleq v^=_u$ when $u \in \mathcal U_1$. This can be read directly from the KKT condition which are in fact necessary and sufficient for the optimality of $P^*_{UV}(\delta)$ since the program satisfies Slater's condition (the program is convex with affine constraints).

  With this notation in hand, 
  \begin{align}
    &\rho_\delta(\hat P_U) - \rho_\delta(P_U)  -\sum_{u\in\mathcal U} \max(0,z_u) (1+i_{uv^>_u}(\delta))\nonumber\\
    &\qquad\qquad\qquad\qquad -\sum_{u\in\mathcal U} \min(0,z_u) (1+i_{uv^<_u}(\delta))\nonumber\\
    &\leq \sum_{u \in \mathcal U} \frac1p z_u^2 \leq  \frac{|\mathcal U|}p \norm{\hat P_U - P_U}^2.
  \end{align}
  Since $\sum_{u\in\mathcal U} z_u = 0$ by definition,
  \begin{align}
    &\sum_{u\in\mathcal U} \max(0,z_u) (1+i_{uv^>_u}(\delta)) + \min(0,z_u) (1+i_{uv^<_u}(\delta)) \nonumber\\
    &\quad= \sum_{u\in\mathcal U} \max(0,z_u) i_{uv^>_u}(\delta) + \min(0,z_u) i_{uv^<_u}(\delta) \\
    &\quad= \sum_{u\in\mathcal U} \max_{\lambda_u \in [i_{uv^<u}(\delta),i_{uv^>u}(\delta)]} ~\lambda_u z_u \\
    &\quad = \max_{\lambda\in\Lambda(\delta)} ~\langle \lambda_U, z_U\rangle.
  \end{align}
  Whence the stated inequality with $\kappa' = \nicefrac{|\mathcal U|}p$.
\end{IEEEproof}

\subsection{Tailoring the Berry-Esseen Theorem to our needs}

\begin{IEEEproof}[Proof of \Cref{lem:BE}]
  Let us proceed to a normalization step (the same as in the proof of \Cref{prop:largest_variance} in fact) to apply \cite[Theorem~1.1]{raivc2019multivariate} as is. Consider the random vectors of $\mathbb R^{\mathcal U}$ given by
  \begin{equation}
    X_t = \frac1{\sqrt n} (\diag P_U)^{-\nicefrac12}(\mathds 1_{U_t} - P_U).
  \end{equation}
  They are i.i.d. with zero mean, live in $w_U^\perp$ (the hyperspace orthogonal to $w_U \in \mathbb R^{\mathcal U}$, the vector with components $w(u) = \sqrt{P(u)}$), have covariance matrix in $\mathbb R^{\mathcal U}$:
  \begin{equation}
    \mathbb E[X_t X_t^\top] = \frac1n (I_{\mathcal U} - w_U w_U^\top).
  \end{equation}
  Since $\norm{w_U}_2 = 1$, this matrix is simply a scaling of the projection matrix onto $w_U^\perp$. Therefore, $X_t$ seen as vectors in $w_U^\perp$ (a Euclidean space of dimension $|\mathcal U|-1$ inheriting the scalar product of $\mathbb R^{\mathcal U}$) have covariance equal to $\nicefrac1n \,\mathrm{id}_{w_U^\perp}$ (where $\mathrm{id_E}$ naturally denotes the identity over $E$); indeed, $\mathbb E[\langle X_t, y_U \rangle\langle X_t, z_U \rangle] = \langle y_U, z_U \rangle/n$ for all $y_U, z_U \in w_U^\perp$.

  Applying \cite[Theorem~1.1]{raivc2019multivariate} to the sum $\sum_{t=1}^n X_t$ in the space $w_U^\perp$, we obtain for all $A \subset w_U^\perp$ convex (or complement of a convex set):
  \begin{equation}
    \left| \mathbb P\!\left[\sum_{t=1}^n X_t \in A\right] -  \mathbb P\!\left[\tilde Z_U \in A\right] \right| \leq C'\sum_{t=1}^n \mathbb E[\norm{X_t}_2^3],
  \end{equation}
  where $\tilde Z_U$ is a standard normal vector in $w_U^\perp$ and $C'$ is a constant that only depends on $|\mathcal U|$. Note that
  \begin{equation}
    \norm{X_t}_2^2 = \frac1n \frac{1-P(U_t)}{P(U_t)} \leq \frac1n \frac1p,
  \end{equation}
  where $p>0$ denotes the smallest nonzero mass of $P_{UV}$, hence
  \begin{equation}
    \sum_{t=1}^n \mathbb E[\norm{X_t}_2^3]
    \leq \frac1{\sqrt{n p^3}}.
  \end{equation}
  Letting $C = C'/p^{\nicefrac32}$, we have
  \begin{equation}
    \label{eq:BEgeneral}
    \left| \mathbb P\!\left[\sum_{t=1}^n X_t \in A\right] -  \mathbb P\!\left[\tilde Z_U \in A\right] \right| \leq \frac{C}{\sqrt n}.
  \end{equation}
  
  We can obviously recover
  \begin{equation}
    \hat P_U = P_U + \frac1{\sqrt n} (\diag P_U)^{\nicefrac12} \sum_{t=1}^n X_t,
  \end{equation}
  so that for any $s\in\mathbb R$,
  \begin{align}
    &\mathbb P\!\left[\max_{\lambda_U\in\Lambda(\delta)} ~\langle \lambda_U, \hat P_U - P_U\rangle > s\right] \nonumber\\
    &= \mathbb P\!\left[\max_{\lambda_U\in\Lambda(\delta)} ~\left\langle \lambda_U, (\diag P_U)^{\nicefrac12} \sum_{t=1}^n X_t\right\rangle> s\sqrt n\right].
  \end{align}
  In combination with \eqref{eq:BEgeneral},%
  \begin{align}
    &\Bigg| \mathbb P\!\left[\max_{\lambda_U\in\Lambda(\delta)} ~\langle \lambda_U, \hat P_U - P_U\rangle > s\right] \nonumber\\
    &- \mathbb P\!\left[\max_{\lambda_U\in\Lambda(\delta)} ~\left\langle \lambda_U, (\diag P_U)^{\nicefrac12} \tilde Z_U\right\rangle> s\sqrt n\right] \Bigg| \leq \frac{C}{\sqrt n}.
  \end{align}
  The normal vector $Z_U = (\diag P_U)^{\nicefrac12} \tilde Z_U$ is centered with covariance
  \begin{equation}
    \Sigma_U = \diag P_U - P_UP_U^\top,
  \end{equation}
  therefore, as announced,
  \begin{align}
    \left| \mathbb P\!\left[\max_{\lambda_U\in\Lambda(\delta)} ~\langle \lambda_U, \hat P_U - P_U\rangle > s\right]
    - \mathcal P_\delta(s \sqrt n)\right| 
    \leq \frac{C}{\sqrt n}.
  \end{align}
\end{IEEEproof}

\fi

\end{document}